\documentclass[11pt,a4paper]{article}

\usepackage[T1]{fontenc}
\usepackage[utf8]{inputenc} % Remove if using LuaLaTeX or XeLaTeX
\usepackage{graphicx}
\usepackage{amsmath,amssymb}
\usepackage{cite}
\usepackage[colorlinks=true,linkcolor=blue,citecolor=blue,urlcolor=blue]{hyperref}
\usepackage{orcidlink}
\usepackage{QCDEX2026}
\usepackage{xspace}
\usepackage{cprotect}

\def\pythia{{\sc Pythia}}

\def\pdfisr{{\scshape{Pdf2Isr}}\xspace}
\def\ffFsr{{\scshape{Ff2Fsr}}\xspace}

\newcommand{\dglap}{Gribov:1972ri,Lipatov:1974qm,Altarelli:1977zs,Dokshitzer:1977sg}

\newcommand{\PB}{PB}

\newcommand{\apfel}{{\sc Apfel}}
\newcommand{\xfitter}{{\sc xFitter}}

\newcommand{\as}{\ensuremath{\alpha_s}}

\newcommand{\GeV}{\text{GeV}}

\hypersetup{
    colorlinks=false,
    pdfborder={0 0 1},
    urlbordercolor={0 1 0}
}

\begin{document}

% Small workshop logo in the upper-left corner of the first page.
\noindent\includegraphics[width=0.4\textwidth]{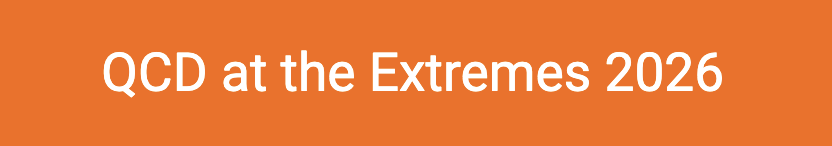}\par
\vspace{0.6em}
\begin{center}
  {\LARGE\bfseries Fragmentation Functions and TMDs with the Parton Branching method\par}
  \vspace{0.8em}
{\large
M. A. Rashad$^{1}$,
H. Abdolmalek$^{2}$,
H. Jung$^{3,4,5,*}$\orcidlink{0000-0002-2964-9845},
and M. Mendizabal$^{5}$\orcidlink{0000-0002-6506-5177}
\par}
 \vspace{0.5em}
  {\small
    $^{1}$Center for High Energy Physics (CHEP-FU), Fayoum University, El-Fayoum, Egypt. \par
    $^{2}$School of Particles and Accelerators, Institute for Research in Fundamental Sciences (IPM), Tehran, Iran\par
    $^{3}$University of Antwerp, Antwerp, Belgium\par
    $^{4}$II. Institut f\"ur Theoretische Physik, Universit\"at Hamburg,  Hamburg, Germany\par
    $^{5}$Deutsches Elektronen-Synchrotron DESY, Germany\par}
  \vspace{0.35em}
  {\small $^{*}$Corresponding author: \href{mailto:hannes.jung@desy.de}{hannes.jung@desy.de}\par}
  \vspace{0.35em}
  {\small\itshape refereed by the conveners of QCDEX2026\par}
\end{center}
\vspace{0.5em}

\begin{abstract}

We extend the Parton Branching (PB) approach to describe the timelike evolution of fragmentation functions at leading and next-to-leading order (LO and NLO). The evolution is formulated in terms of resolvable real emissions and virtual contributions represented by the Sudakov form factor. The collinear PB predictions are benchmarked against \apfel\, showing excellent agreement at NLO. We then determine the collinear pion fragmentation functions through a fit to experimental \(e^+e^-\) annihilation data using the \xfitter\  framework. Furthermore, the PB approach provides a framework for the determination of transverse-momentum-dependent (TMD) fragmentation functions. The developed framework is intended to support the implementation of a final-state parton shower in \pythia, following the approach of \pdfisr\ for initial-state radiation.
\end{abstract}


\section{Introduction}
Fragmentation functions (FFs)$D_a^H(x,\mu^2)$ describe the probability density for a parton \(a\) to produce a hadron \(h\) carrying a fraction \(x\) of the parton's momentum. They play an important role in understanding the hadronization process in high-energy collisions. Since fragmentation functions depend on the evolution scale, their scale dependence is described by the timelike DGLAP evolution equations ~\cite{\dglap}.

The Parton Branching (PB) method ~\cite{Hautmann:2017fcj,Hautmann:2017xtx} provides a framework for solving the DGLAP evolution equations through explicit parton branchings, while also allowing for the determination of transverse momentum distributions. The PB method has previously been developed for spacelike evolution and implemented in the \pdfisr\ framework for initial-state radiation in {\pythia}~\cite{Jung:2025mtd,Bierlich:2022pfr,Sjostrand:2019zhc}. In this work, we extend the PB approach to timelike evolution at leading and next-to-leading order (LO and NLO), providing the basis for a fragmentation-function-based final-state shower (\ffFsr), analogous to \pdfisr.

\section{Timelike Parton-Branching Evolution Equation}

In timelike DGLAP evolution, the Parton Branching (PB) approach formulates the evolution of fragmentation functions in terms of real-emission splitting kernels and the corresponding Sudakov form factor, which accounts for the probability of no resolvable branching between two evolution scales. The evolution equation in the PB approach can be expressed in an integral form as:

\begin{equation}
 \widetilde D_a(x,\mu^2)=\Delta_a^T(\mu^2,\mu_0^2)\,\widetilde D_a(x,\mu_0^2)
 +\sum_b\int_{\mu_0^2}^{\mu^2}\frac{d\mu'^2}{\mu'^2}\,\Delta_a^T(\mu^2,\mu'^2)\,
 \frac{\as(\mu'^2)}{2\pi}\int_x^{1}\frac{dz}{z}\,zP^{R,T}_{ba}(z)\,
 \widetilde D_b\!\left(\frac{x}{z},\mu'^2\right),
\label{eq:timelike-pb-integral}
\end{equation}

The corresponding Sudakov form factor for timelike evolution is given by
\begin{equation}
\Delta_a^T(\mu^2,\mu_0^2)
=
\exp\left[
-\int_{\mu_0^2}^{\mu^2}
\frac{d\mu'^2}{\mu'^2}
\frac{\alpha_s(\mu'^2)}{2\pi}
V_a^T(\mu'^2)
\right],
\label{eq:timelike-sudakov}
\end{equation}
where $V_a^T$ represents the virtual contribution, which is determined from the real-emission splitting kernels using the momentum sum rule. The iterative solution of Eq.~\eqref{eq:timelike-pb-integral} generates a sequence of branchings starting from the initial scale $\mu_0$.

\section{Benchmark of the collinear evolution}

\begin{figure}[htb]
\centering
\includegraphics[width=0.32\linewidth]{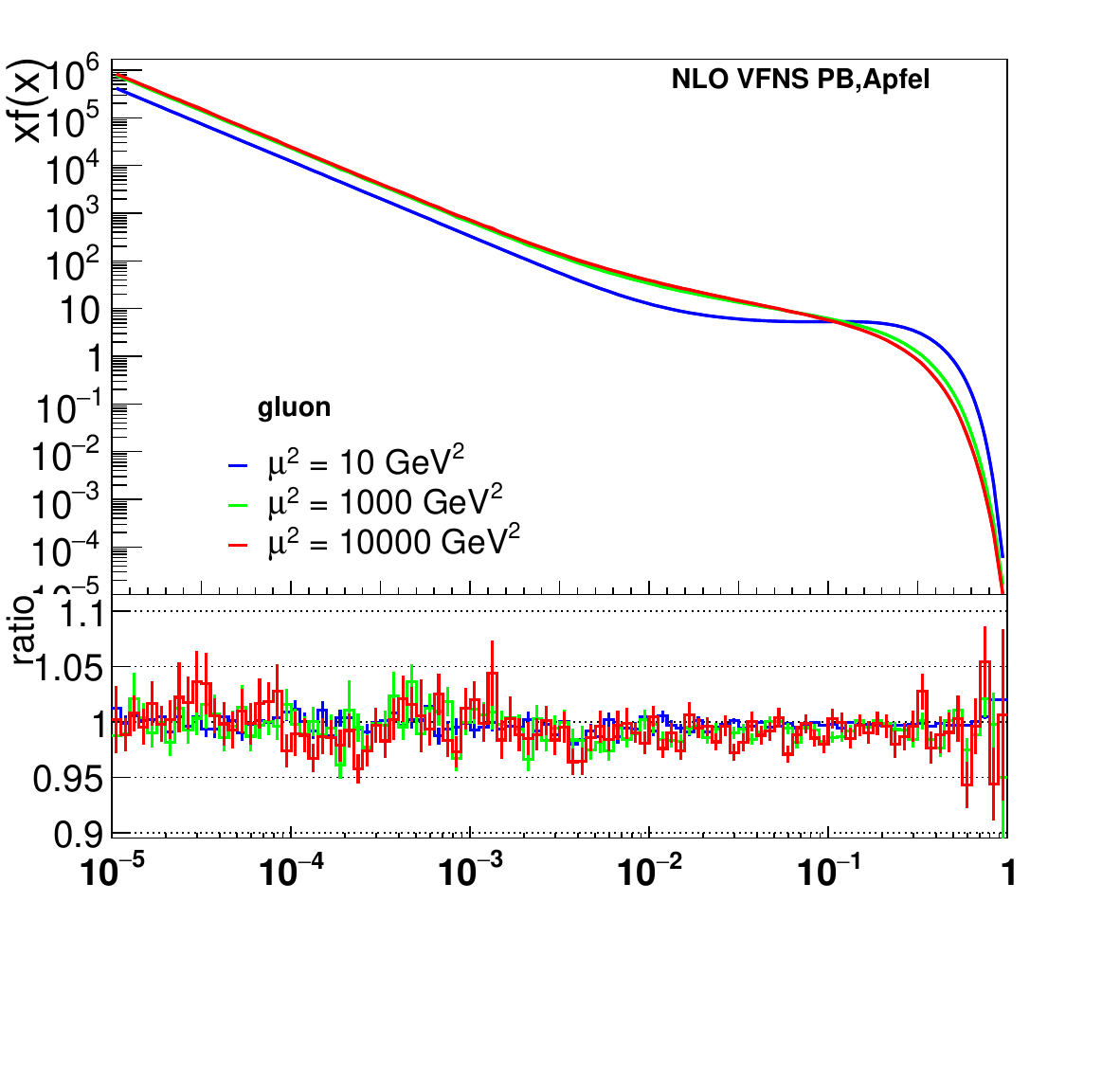}
\includegraphics[width=0.32\linewidth]{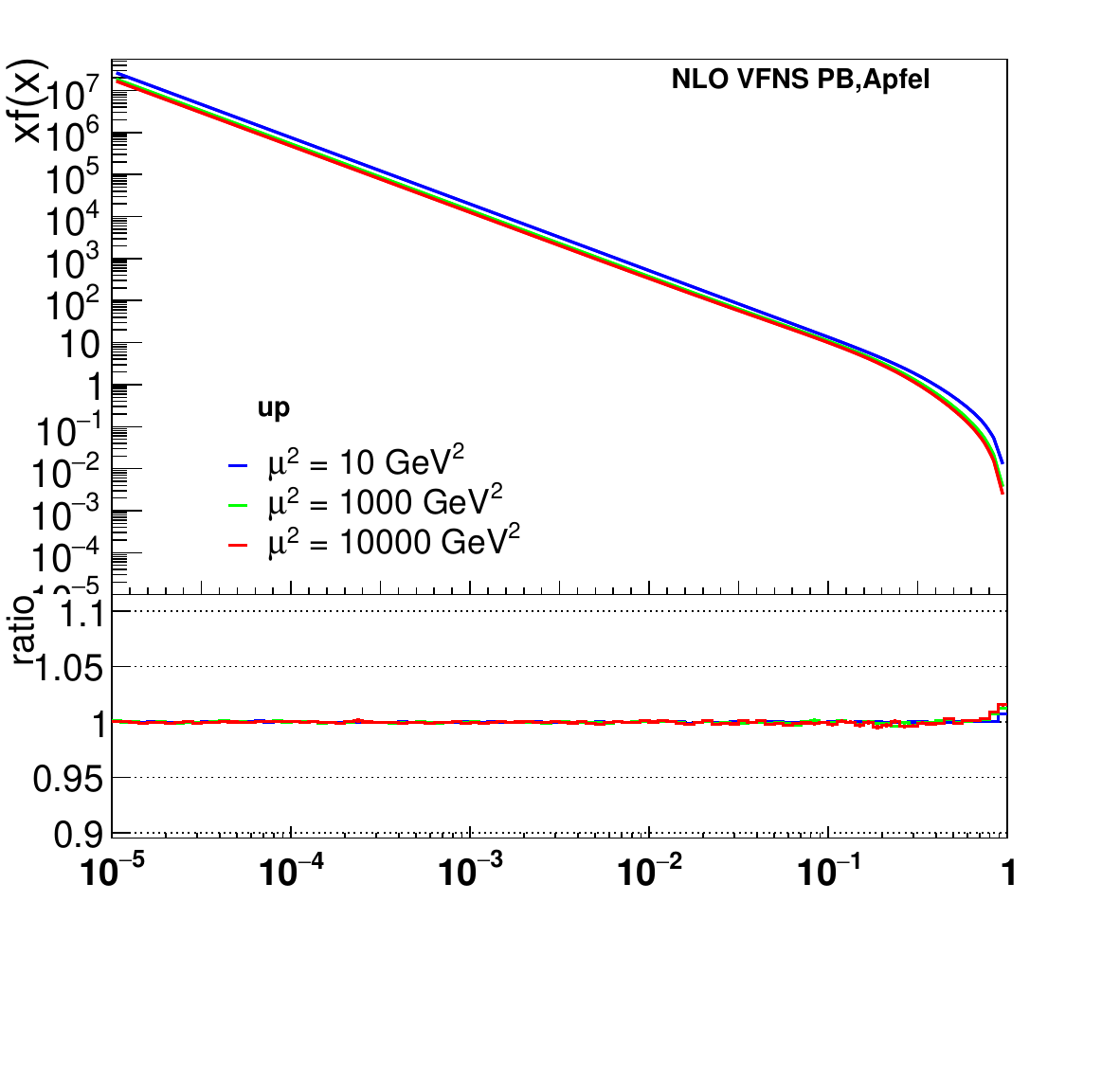}
\includegraphics[width=0.32\linewidth]{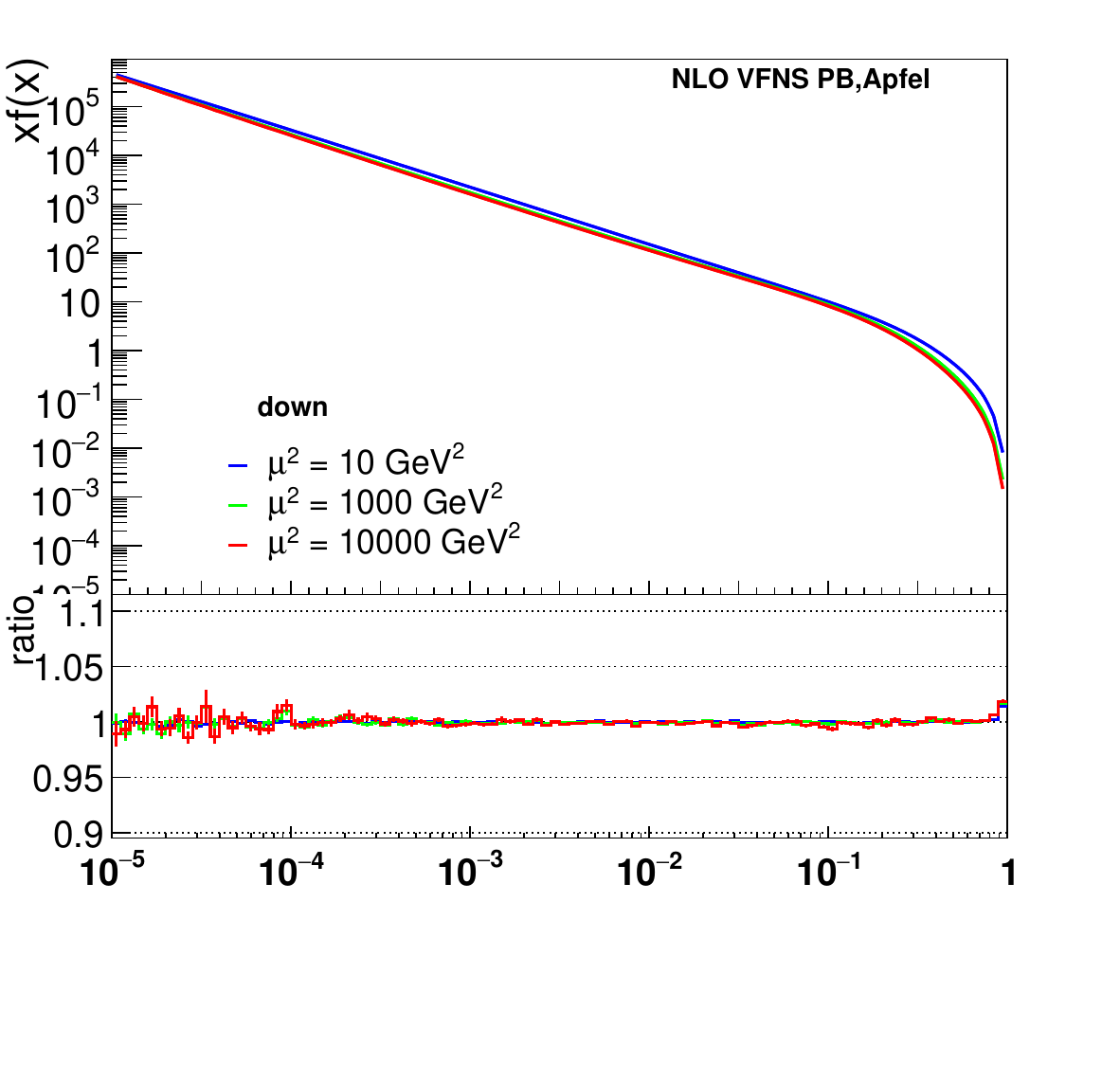}
\cprotect\caption {\small Comparison of the parton distribution obtained with time-like 
evolution at NLO with \apfel~\cite{Bertone:2017gds,Bertone:2013vaa}, using the same initial conditions.}
\label{fig:Validation}
\end{figure}

We validate the collinear evolution of our PB fragmentation functions obtained using \newline\texttt{UPDFEVOLV}~\cite{Jung:2026updfevolv}, by comparing the predictions with those obtained from existing evolution packages, such as such as \apfel~\cite{Bertone:2013vaa, Bertone:2017gds}. The evolution is performed at a starting scale $Q_0 = 1.37$ GeV, with $\alpha_s(m_Z) = 0.118$, and using the NLO splitting kernels. The initial distribution of the pion fragmentation functions is taken from Ref.~\cite{Albino:2005me}. Using the same initial conditions, we obtain excellent agreement with APFEL, as shown in Fig.~\ref{fig:Validation}. The small fluctuations in the PB predictions arise from statistical uncertainties associated with the limited Monte Carlo event sample. Predictions for the TMD fragmentation functions will be presented in a forthcoming publication.

\section{Fit of collinear pion fragmentation functions}

The collinear pion fragmentation functions~\cite{Abdolmaleki:2021yjf} are extracted by fitting inclusive pion-production data from $e^+e^-$ annihilation at different center-of-mass energies using the xFitter framework~\cite{Alekhin:2014irh}, incorporating the timelike PB evolution implemented in \texttt{UPDFEVOLV}. The fit is performed at NLO, and starting energy scale $Q_0^2 = 1.9$ GeV$^2$, with $\alpha_s(m_Z) = 0.118$, and within the zero-mass variable-flavour-number scheme (ZMVFNS).

At the initial scale, the pion fragmentation functions are parametrized as

\begin{equation}
D_i^\pi(z,Q_0) =
\frac{N_i z^{\alpha_i}(1-z)^{\beta_i}
\left[1+\gamma_i(1-z)^{\delta_i}\right]}
{B(2+\alpha_i,\beta_i+1)
+\gamma_i B(2+\alpha_i,\beta_i+\delta_i+1)},
\label{eq:pionFF}
\end{equation}

where $N_i$, $\alpha_i$, $\beta_i$, $\gamma_i$, and $\delta_i$ are free fit parameters, and $B(a,b)$ denotes the Euler beta function. The index $i$ labels the different parton contributions, including the $u$-, $d$-, and $s$-quarks and the gluon. Heavy-quark fragmentation functions are generated dynamically during the evolution, without assuming intrinsic heavy-flavour contributions.

\begin{figure}[htb]
\centering
\includegraphics[width=0.45\linewidth]{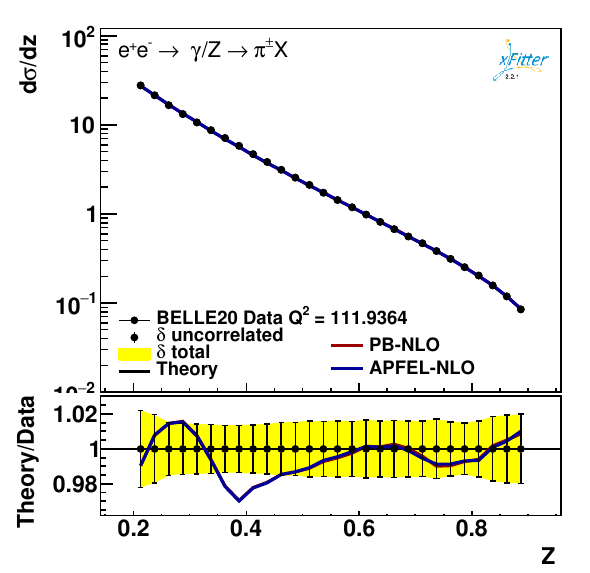}
\includegraphics[width=0.45\linewidth]{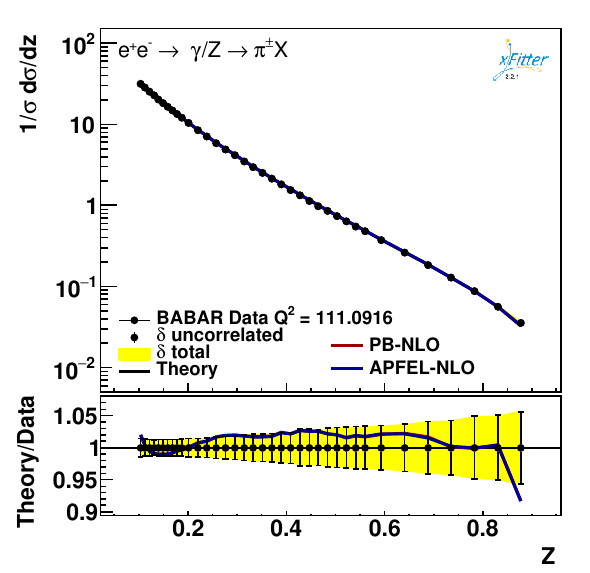}
\includegraphics[width=0.45\linewidth]{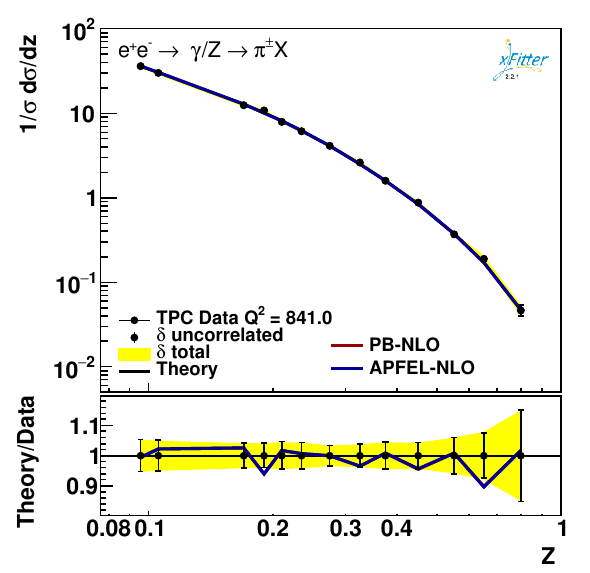}
\includegraphics[width=0.45\linewidth]{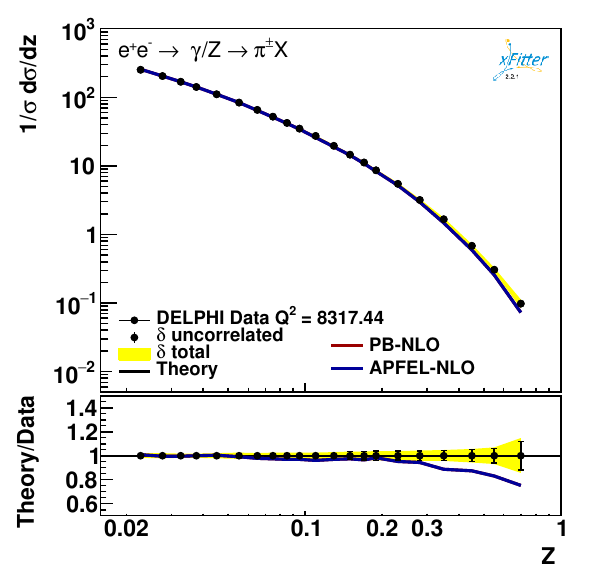}
\cprotect\caption {\small Comparison of the fitted pion-production cross sections with experimental data from  BELLE~\cite{Belle:2020pvy}, BaBar~\cite{BaBar:2013yrg}, TPC~\cite{TPCTwoGamma:1988yjh} and DELPHI~\cite{DELPHI:1998cgx}.}
\label{fig:FitDataComparion}
\end{figure}

\begin{figure}[htb]
\centering
\includegraphics[width=0.32\linewidth]{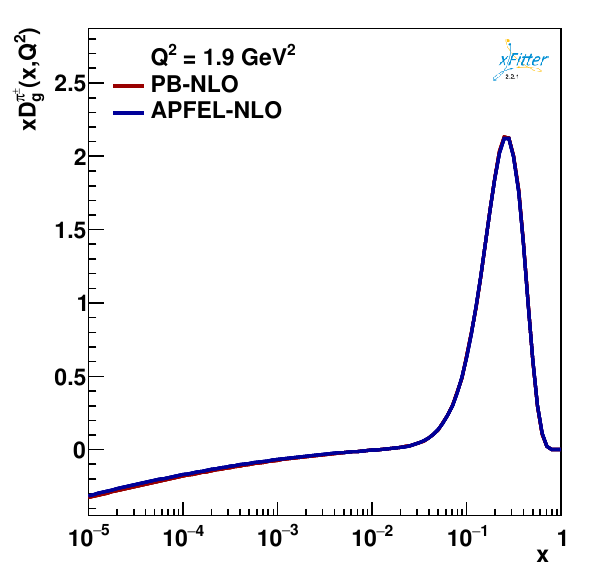}
\includegraphics[width=0.32\linewidth]{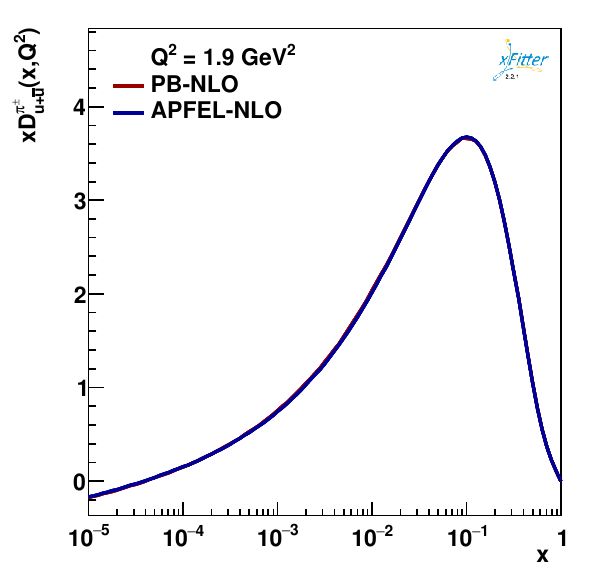}
\includegraphics[width=0.32\linewidth]{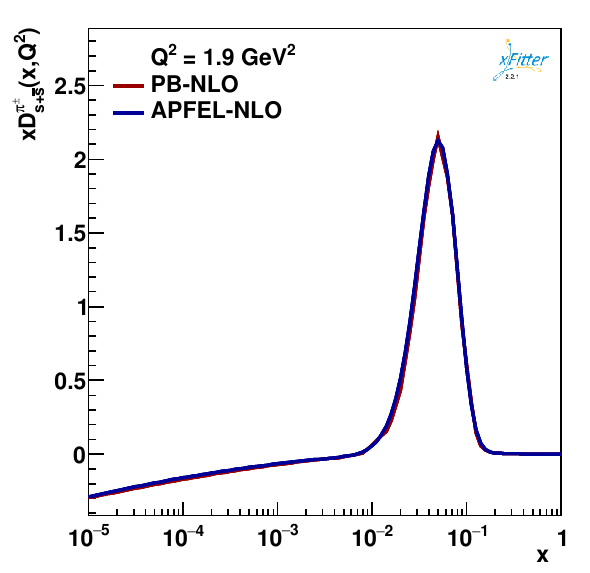}
\includegraphics[width=0.32\linewidth]{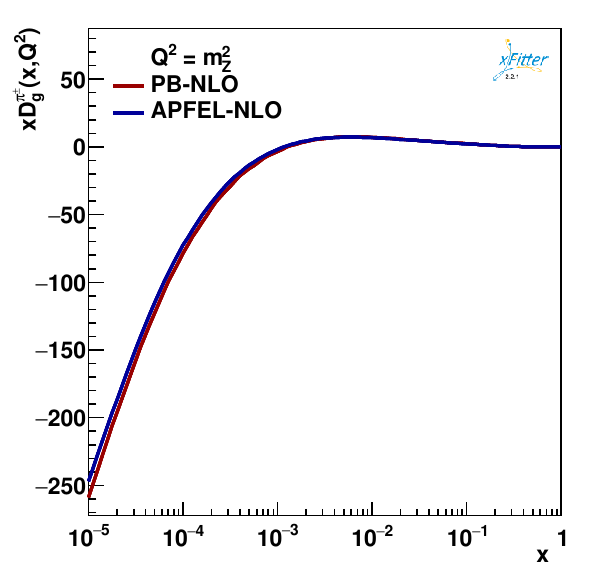}
\includegraphics[width=0.32\linewidth]{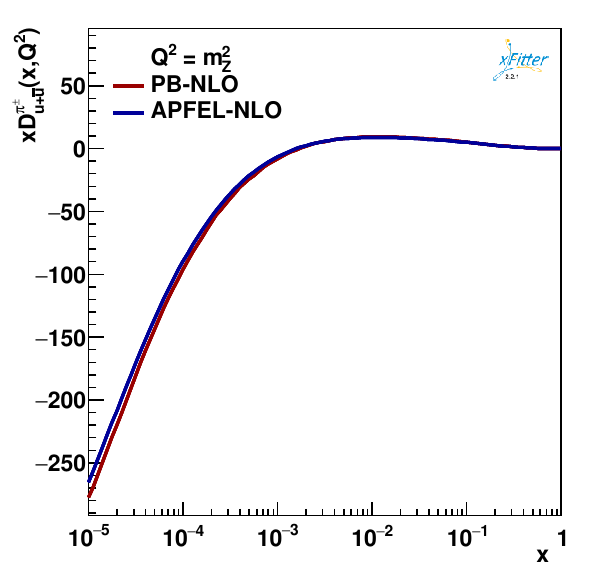}
\includegraphics[width=0.32\linewidth]{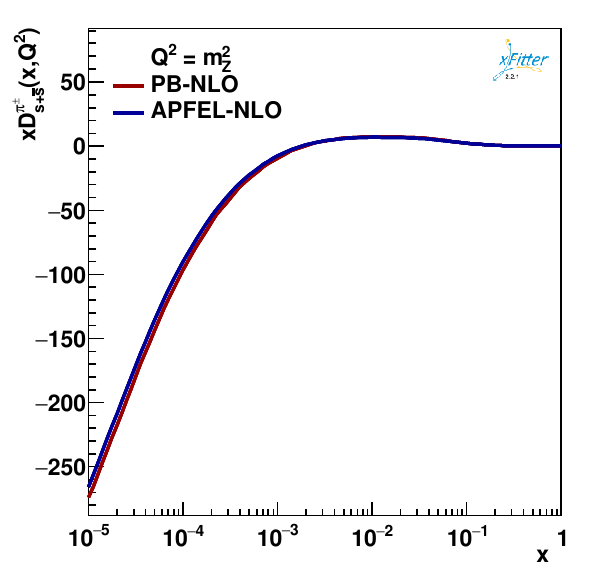}

\cprotect\caption{Comparison of the fitted gluon, up-quark, and strange-quark pion fragmentation functions obtained using \PB\ and \apfel\ at $Q_0^2 = 1.9,\GeV^2$ and $Q^2=m_{Z}^2$.}
\label{fig:fit}
\end{figure}

The fit yields an overall $\chi^2/\mathrm{ndf}$ of 1.21, indicating a good description of the experimental data. Fig.~\ref{fig:FitDataComparion} compares the resulting predictions with measurements from different experiments. The fitted gluon, up-quark, and strange-quark fragmentation functions are shown in Fig.~\ref{fig:fit} at the initial scale $Q_0^2 = 1.9\,\mathrm{GeV}^2$ and at $Q^2 = m_Z^2$, comparing the PB evolution with APFEL.

\section{Summary and outlook}

We developed the timelike PB evolution for fragmentation functions based on the Sudakov form factor, providing a framework for the description of both collinear and TMD fragmentation functions.The collinear evolution was benchmarked against APFEL, showing excellent agreement at NLO. Furthermore, the pion fragmentation functions were parametrized using the PB method within the xFitter framework, with a starting scale of $Q_0^2 = 1.9,\mathrm{GeV}^2$. The fit yields an overall $\chi^2/\mathrm{ndf} = 1.21$, indicating a good description of the experimental data. Further studies of the TMD fragmentation-function predictions will be presented in a forthcoming publication.

\clearpage

\bibliographystyle{unsrt}

\bibliography{QCDEX2026}

\end{document}